\documentclass[letterpaper]{article}

\usepackage{aaai2027}
\usepackage[hyphens]{url}
\usepackage{graphicx}
\usepackage{natbib}
\usepackage{caption}
\usepackage{amsmath}
\usepackage{amssymb}
\usepackage{booktabs}
\usepackage{array}
\usepackage{multirow}

\newcommand{\method}{\textsc{Sieve-Guard}}
\newcommand{\sieveroot}{\textsc{Sieve-root}}
\newcommand{\bench}{\textsc{EvidenceSurvivalBench}}

\title{Will This Answer Survive More Search?\\Forecasting Evidence Fragility in Generative Search}
\author{Xingfu Zhou, Pengfei Wang\corresponding}
\affiliations{
National University of Defense Technology\\
Changsha, Hunan, China\\
zhouxingfu17@nudt.edu.cn, pfwang@nudt.edu.cn
}

\begin{document}
\maketitle

\begin{abstract}
Generative search answers questions from a handful of top-ranked pages, implicitly treating the
retrieved context as sufficient evidence. Yet Web evidence is a selected view: query wording,
ranking, duplication, and source accessibility determine what becomes visible. We formulate
\emph{directional evidence fragility forecasting}: from the current answer and evidence prefix,
predict whether, when, and in which correctness direction the verdict will first flip within a fixed
further-search budget. \bench{} contains 1,200 news and scientific claims as cumulative
provenance-root trajectories, plus a 120-claim live-Web stress-test collection. The evidence-only
\sieveroot{} forecaster collapses derivative pages into provenance roots and combines the stance
composition of independent roots with prior-prefix verdict instability in a landmark competing-risk
model. For resource allocation, \method{} fuses this evidence forecast with reported confidence. On
a frozen untouched confirmation,
\sieveroot{} improves directional macro-AUROC over self-confidence by .0387 (claim-clustered 95\%
CI [.0171, .0645]), with gains for four of five generators and lower exact-time NLL. At a fixed 60\% admission budget, \method{} discovers 89.6\% of future flips, compared with
80.7\% for confidence-based control. \method{} therefore turns
answer stability into a falsifiable, actionable forecast: whether the current answer will survive
more search.
\end{abstract}

\section{Introduction}

Consider a generative-search system that retrieves five pages supporting a clinical claim with 90\% reported
confidence, yet all five cite a single preprint. Deeper search exposes the trial registry: the
declared primary outcome (28-day mortality) was not statistically significant; only a secondary
endpoint showed benefit. The answer flips from \textsc{Support} to \textsc{Insufficient}. This
scenario illustrates a gap: page agreement does not guarantee evidence sufficiency---ten agreeing
pages may still be one source repeated ten times. Current answers
condition on what was retrieved, not on whether the conclusion would survive what remains unseen.

Self-confidence captures useful internal uncertainty, but not the
external search state: whether ten pages represent ten independent observations or ten rewrites of
one report, which source classes remain uncovered, or what a counter-evidence query may reveal.
Agreement across repeated generations \cite{manakul2023selfcheck} can likewise mislead when every
sample is locked into the same retrieval state \cite{julka2026lockin}. Answer confidence and evidence structure are therefore
distinct signals. We treat self-confidence as a strong external baseline. In \sieveroot{},
provenance roots prevent derivative pages from receiving repeated source-level votes, while
root-balanced stance composition and prior-prefix verdict instability define the evidence-only
forecast state.

\begin{figure*}[t]
\centering
\includegraphics[width=.94\textwidth]{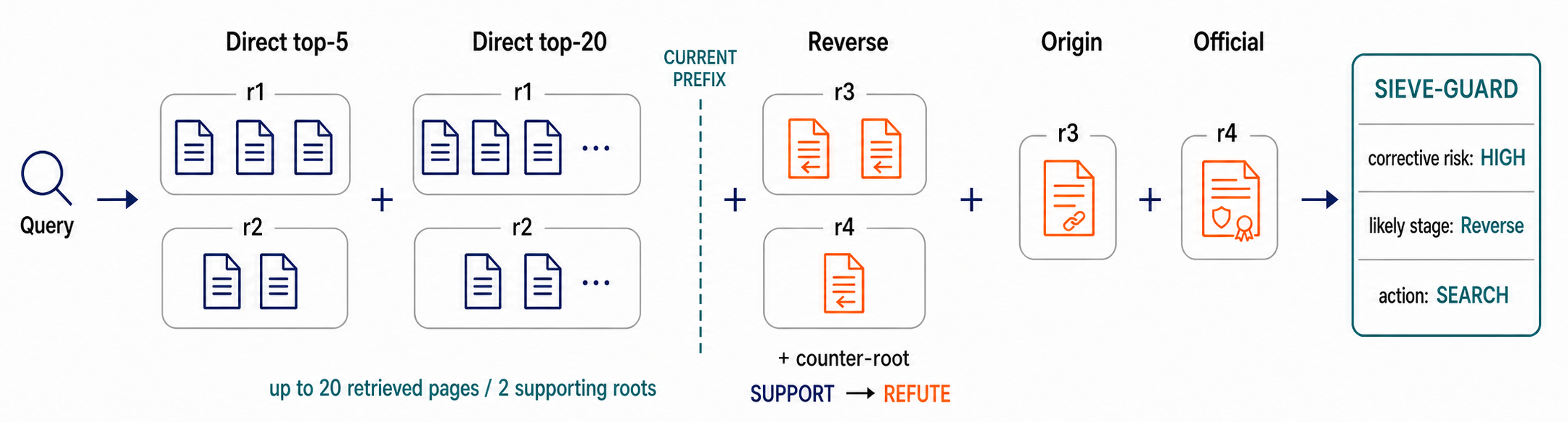}
\caption{Forecasting from a cumulative evidence prefix. Pages arrive cumulatively; document
glyphs are schematic, capsules mark provenance roots, and color denotes stance. At direct top-20,
up to 20 retrieved pages are collapsed before each root receives one stance vote. From this
illustrative prefix, \method{} forecasts a corrective flip at Reverse and continues search.}
\label{fig:trajectory}
\end{figure*}

Retrieval robustness work has shown sensitivity to query perturbations \cite{percin2025query},
document permutations \cite{zhang2026stable}, and counterfactual evidence
\cite{hong2024gullible,qin2026counterfactual}. We ask a different operational question: can a system
forecast its own answer reversal under a declared evidence-expansion policy? This shift makes the
target observable. Fix a question, an initial retrieval policy, and a sequence of additional evidence
channels. The current answer either survives the trajectory or first changes at a measurable step. A
flip may be \emph{corrective} (wrong to right), \emph{harmful} (right to wrong), or \emph{lateral}
(wrong to a different wrong verdict). This preserves the original question while making the forecast
actionable; Figure~\ref{fig:trajectory} marks the boundary between the observed prefix and realized suffix.

Our contributions are:
\begin{itemize}
    \item \textbf{Task and benchmark.} We formulate directional evidence fragility forecasting---the
    stage and correctness direction of the first reversal under a fixed five-stage policy---and release
    1,200 provenance-aware news/science trajectories plus 120 live-Web claims.

    \item \textbf{Directional evidence-state forecasting.} \sieveroot{} collapses derivative pages into
    provenance roots and models competing flip risks from the stance composition of independent
    roots and prior-prefix answer instability.

    \item \textbf{Forecasting and control.} On 180 untouched claims, \sieveroot{}
    improves directional macro-AUROC by .0387 over self-confidence (95\% CI [.0171, .0645]).
    At a fixed 60\% admission budget, \method{} discovers 89.6\% rather than 80.7\% of future
    flips, and in a post-hoc matched-discovery comparison uses 26.7\% fewer answer-generation
    tokens.
\end{itemize}

\section{Related Work}

\paragraph{Grounded generation.}
RAG models condition generation on external passages
\cite{karpukhin2020dpr,lewis2020rag,borgeaud2022retro,izacard2023atlas,shi2024replug}.
WebGPT, GopherCite, and ALCE expose supporting sources
\cite{nakano2021webgpt,menick2022gophercite,gao2023alce}, while RARR revises claims after
post-hoc research \cite{gao2023rarr}. FActScore and VeriScore evaluate the factual support of
verifiable claims \cite{min2023factscore,song2024veriscore}. These systems and metrics assess
grounding or factuality of the produced answer; we instead forecast whether a particular verdict
will survive a declared sequence of future evidence expansions.

\paragraph{Robust and adaptive retrieval.}
Query changes, document order, and conflicting passages can alter retrieval-augmented outputs
\cite{percin2025query,zhang2026stable,yoran2024robust,hong2024gullible}. Counterfactual RAG
separates decisive from correlated evidence \cite{qin2026counterfactual}. Active systems decide
when or how to retrieve
\cite{jiang2023flare,asai2024selfrag,jeong2024adaptive,su2024dragin,moskvoretskii2025adaptive};
sufficiency and
reliability methods abstain or reweight sources \cite{qiu2026sure,hwang2025reliability},
counterfactual risk control predicts current error \cite{chen2024risk}, and
Stop-RAG estimates retrieval-iteration value \cite{park2025stoprag}. Retrieval-state lock-in shows
why repeated agreement may still reflect one defective state \cite{julka2026lockin}. Our fixed
trajectory isolates a different target: the time and direction of the first future verdict change,
evaluated separately from the utility of a controller.

\paragraph{Provenance and forecasting.}
Duplicate detection, provenance inference, and source-dependence-aware truth discovery distinguish
page count from evidence multiplicity
\cite{broder1997resemblance,zhang2021provenance,dong2009source}; multi-source RAG further demonstrates
source-dependent answers \cite{li2026sourcedependence}. Calibration measures probabilistic
reliability \cite{guo2017calibration}, and selective classification trades prediction risk against
coverage \cite{geifman2017selective}. Competing-risk survival models represent both event type and
time \cite{schmid2021competing,lee2018deephit}. We adapt this machinery to cumulative search, where
the event is the first
answer flip, its cause is corrective, harmful, or lateral, and every feature is restricted to the
current evidence prefix.

\section{Directional Evidence Fragility}

For claim $q_i$, let $E_i^{(0)}\subseteq E_i^{(1)}\subseteq\cdots\subseteq E_i^{(B)}$, with $B=4$, be the
five cumulative prefixes produced by the fixed sequence direct top-5, direct top-20, reverse search,
origin tracing, and official/registry search. A provenance mapping $g(d)=r$ assigns each page $d$ to
an underlying evidence root $r$; derivative pages can therefore enlarge $E$ without adding a new
root. Generator $G$ produces verdict
\begin{equation}
\begin{split}
  \hat y_i^{(b)}&=G(q_i,E_i^{(b)}),\\
  \hat y_i^{(b)}&\in\{\textsc{Support},\textsc{Refute},\textsc{Conflict},\textsc{Insufficient}\}.
\end{split}
\end{equation}
At a landmark $t<B$, the first future flip relative to the current verdict is
\begin{equation}
  T_{it}=\min\{k\in\{t+1,\ldots,B\}:\hat y_i^{(k)}\ne \hat y_i^{(t)}\}.
\end{equation}
If no flip is observed by $B$, $T_{it}$ is right-censored. Let
$a_i^{(b)}=\mathbf{1}[\hat y_i^{(b)}=y_i^*]$ denote correctness against benchmark gold. The cause of
an observed first flip is
\begin{equation}
 C_{it}=\begin{cases}
 \mathrm{corrective},&a_i^{(t)}=0,\ a_i^{(T_{it})}=1,\\
 \mathrm{harmful},&a_i^{(t)}=1,\ a_i^{(T_{it})}=0,\\
 \mathrm{lateral},&a_i^{(t)}=a_i^{(T_{it})}=0.
 \end{cases}
\end{equation}
A forecaster receives only information available at $t$ and predicts cause-specific cumulative
incidence and the survival curve
\begin{equation}
  S_{it}(k)=P(T_{it}>k\mid q_i,E_i^{(0:t)},\pi),\quad k>t.
\end{equation}
The probability is conditional on declared policy $\pi$, provider snapshot, cutoff date, and source
eligibility rules. It is neither a universal truth probability nor a claim that the Web is enumerable.

\paragraph{Four-state horizon transition.}
We also predict $Z_{it}=(a_i^{(t)},a_i^{(B)})\in\{00,01,10,11\}$. The model outputs
$p_{00},p_{01},p_{10},p_{11}$, $q_{\mathrm{now}}=p_{10}+p_{11}$, and
$q_{\mathrm{after}}=p_{01}+p_{11}$. This head distinguishes ``currently likely wrong but repairable''
from ``currently likely right and vulnerable'' without reducing the joint outcome to
$P(\mathrm{corrective})-P(\mathrm{harmful})$.

\paragraph{Generator-specific outcomes.}
The retrieved pages are reusable benchmark objects, but flips are properties of a configured answerer.
We therefore index labels by landmark $t$, generator $m$, decoding prompt $p$, and model snapshot:
$T_{itmp}$ and $C_{itmp}$. The benchmark release separates immutable page/root trajectories from generator-specific
verdict overlays. We evaluate one frozen pooled model separately on each generator's untouched-claim
subset. Its features may include generator identity, but never a test label; this is per-generator
consistency, not train-one/test-another transfer. A separate post-hoc diagnostic removes generator
identity and trains on the other four answerers before testing the held-out answerer.

\paragraph{Forecast origin and correctness.}
We evaluate rolling landmarks after every observed prefix, including the direct top-5 origin. At step
$t$, the feature builder receives only $E_i^{(0:t)}$ and metadata already logged by then. It cannot
read final root counts, later stances, the gold verdict, or whether a later query succeeds. Gold is
used only to form training/evaluation labels. The benchmark-gold verdict $y_i^*$ comes from frozen
source-dataset human labels, independent of retrieved pages and generator outputs. A system that always predicts one verdict can
have zero flip rate but poor accuracy.

\section{EvidenceSurvivalBench}

\bench{} draws news claims from AVeriTeC \cite{schlichtkrull2023averitec} and scientific claims from
SciFact \cite{wadden2020scifact} and Evidence Inference \cite{deyoung2020evidence}.
Table~\ref{tab:benchmark-composition} separates the four resources by experimental role. Natural
claims estimate prevalence, conflict-enriched claims stress-test the phenomenon, and the frozen
confirmation supports the multi-generator forecasting and control results.

\begin{table}[!b]
\centering
\small
\setlength{\tabcolsep}{3pt}
\begin{tabular}{@{}l>{\raggedright\arraybackslash}p{.49\columnwidth}r@{}}
\toprule
Resource & Evaluation role & Claims\\
\midrule
Base benchmark & fragility prevalence and timing & 1,200\\
Development & model and policy selection & 236\\
Frozen confirmation & forecasting and control & 180\\
Live-Web & provider-shift collection & 120\\
\bottomrule
\end{tabular}
\caption{Released resources and their roles. The base benchmark uses a group-aware 720/240/240 split.}
\label{tab:benchmark-composition}
\end{table}

\paragraph{Trajectory construction.}
Each claim receives five online cumulative prefixes: direct top-5; direct top-20 (expands the same
search); reverse or counter-evidence search; original-source/citation tracing; and official-record,
trial-registry, or gray-literature search. A step adds pages but never removes prior pages. Direct
top-5 and top-20 share one paid search; reverse, origin, and official/registry each consume one query,
totaling four searches per fixed policy. Query templates are claim-conditioned but frozen before test
execution. A separate adjudicated eligible-root pool supplies reference outcomes for offline
analysis; it is not a sixth search stage. We report both the deployable five-prefix horizon and this
broader adjudication horizon.

\paragraph{Splits and live-Web protocol.}
The base split respects event, topic, trial identity, canonical URL, and connected provenance
component; natural/challenge status is assigned before prompt development. Confirmation claims come
from frozen source snapshots after excluding all prior text, record, group, and native-root overlaps.
The live-Web collection disables provider answers and logs requests, ordering, scores, URLs, text,
latency, and credits.

\paragraph{Provenance and release.}
The frozen 1,200-claim benchmark uses dataset-native event, paper, and trial identifiers as provenance
roots; labels do not depend on a model's copy/origin judgment. The separate multi-generator
development/confirmation analyses and live-Web collection use machine stance and the deterministic
pair-local construction below. Page records retain query, rank, score, timestamp, stance, root, source
class, and relation; trajectory manifests retain ordered page IDs, verdict, model, prompt hash, and
search count. Licensed text is released where permitted, otherwise as URL, metadata, hash, and
permissible spans.

\section{SIEVE-Guard}

\method{} is a post-retrieval reliability layer. It sits between an existing search/RAG system and
its user, observes the current answer and evidence prefix, and returns a directional stability
certificate for a fixed-stage decision interface. The main \sieveroot{} model uses a root-normalized stance state while
excluding self-confidence; self-confidence is an external baseline, and root-plus-confidence is a
fusion variant. The guard does not modify or fine-tune the generator, generate free-form queries,
or select among channels: \textsc{Search-next} always reveals the next stage of the declared
trajectory.

\subsection{Provenance-Root Normalization and Evidence State}

For each trajectory prefix, \sieveroot{} constructs a high-precision provenance graph by exhaustively
applying fixed URL, content, and title rules to every pair of currently visible pages. Direct-copy
and shared-origin connected components collapse to roots. Pages within each root are first averaged
into one root-level stance. Support/refute fractions, stance conflict, and the absolute stance margin
are then computed across roots with equal root weight: derivative pages do not receive separate
source-level votes. This root-balanced stance composition, together with prior-prefix verdict
instability, forms the predictive core. Independent-root count, echo concentration, source-class
coverage, rank, and cross-query capture are auxiliary descriptions of the visible search state;
rank and provider relevance scores are exposure variables, never truth labels.

The deterministic pair-local rule adds \emph{direct-copy} when canonical URLs match or content
5-shingle Jaccard is at least .85. It adds \emph{shared-origin} when title-token Jaccard is at
least .90 and content 5-shingle Jaccard is at least .55; all other pairs remain unconnected. A prefix
graph uses only visible endpoints, so neither terminal candidates nor suffix pages affect an edge.
Duplicates may change rank features but cannot increment independent-root count.

\paragraph{Human validation.}
Three annotators independently judged 200 page pairs before the untouched test was frozen.
Among 35 majority-resolved pairs labeled \emph{direct-copy} by the legacy automatic annotator, 32
were confirmed as merge relations (91.4\%; 93.9\% with sampling weights), motivating our
high-confidence copy branch.

\begin{equation}
\begin{aligned}
 \bar{s}_{rt}&=\frac{1}{|D_{rt}|}\sum_{d\in D_{rt}}s(d),\\
 u_t^{+}&=\frac{1}{|R_t|}\sum_{r\in R_t}\mathbf{1}[\bar{s}_{rt}>0],\\
 u_t^{-}&=\frac{1}{|R_t|}\sum_{r\in R_t}\mathbf{1}[\bar{s}_{rt}<0].
\end{aligned}
\end{equation}
Here, $R_t$ is the visible root set, $D_{rt}$ contains the visible pages assigned to root $r$, and
$s(d)\in\{-1,0,+1\}$ is a signed page stance. Each root contributes one $\bar{s}_{rt}$ before the support/refute fractions are
computed. Derivative pages may affect within-root aggregation and exposure statistics, but they do
not become additional independent-source votes. The absolute root margin
$|\frac{1}{|R_t|}\sum_r\bar{s}_{rt}|$ records consensus strength.

\begin{table}[t]
\centering
\small
\setlength{\tabcolsep}{4pt}
\begin{tabular}{p{0.29\columnwidth}p{0.61\columnwidth}}
\toprule
Feature family & Prefix-only measurements\\
\midrule
Evidence units & independent-root coverage, page/root echo HHI\\
Root stance & support/refute fractions, absolute root margin\\
Coverage & observed source-class coverage\\
Exposure & reciprocal rank, cross-query capture\\
Prefix dynamics & prior-prefix verdict disagreement\\
\bottomrule
\end{tabular}
\caption{Prefix-only evidence state. Provenance roots define independent evidence units; stance is
aggregated within roots before roots receive equal weight. Every measurement is computed from the
currently visible prefix.}
\label{tab:features}
\end{table}

\subsection{Landmark Competing-Risk Hazard}

At landmark $t$, every future interval $k=t+1,\ldots,B$ receives an at-risk row with outcome
$z_{itk}\in\{0,\mathrm{c},\mathrm{h},\mathrm{l}\}$ for no event, corrective, harmful, or lateral
first flip. Risk sets end at that event, excluding later oscillations. Competing-risk models represent
both event type and event time \cite{schmid2021competing,lee2018deephit}; our deliberately simple
estimator is an unweighted L2 multinomial logistic model over the prefix-only feature vector $x_i^{(t)}$ (Table~\ref{tab:features}):
\begin{equation}
 h_{itk}^{r}=P(z_{itk}=r\mid T_{it}\ge k,x_i^{(t)},t,k),\quad r\in\{0,\mathrm{c},\mathrm{h},\mathrm{l}\}.
\end{equation}
The interval-specific baseline is encoded by $(t,k)$ indicators. With $S_{it}(t)=1$, event mass (for $r\ne0$) and
survival are
\begin{equation}
\begin{split}
 m_{itk}^{r}&=S_{it}(k-1)h_{itk}^{r},\\
 S_{it}(k)&=\prod_{j=t+1}^{k}h_{itj}^{0}.
\end{split}
\end{equation}
The cause probability is $p_{it}^{r}=\sum_{k=t+1}^{B}m_{itk}^{r}$. Training minimizes multinomial
negative log likelihood without class weights. Regularization $C\in\{.01,.1,1,10\}$ is chosen by
claim-grouped nested cross-validation.

\subsection{Four-State Transition Head}

A second unweighted L2 multinomial logistic model maps the same prefix-only state to
$Z_{it}\in\{00,01,10,11\}$. It outputs $p_{00},p_{01},p_{10},p_{11}$ and the derived current and
horizon correctness probabilities
\begin{equation}
 q_{\mathrm{now}}=p_{10}+p_{11},\qquad q_{\mathrm{after}}=p_{01}+p_{11}.
\end{equation}
The transition head retains the joint dependence that two independently fitted binary heads would lose.
All models share landmark/step, current-verdict, domain, and generator covariates. \sieveroot{} adds
the root-normalized evidence state while excluding reported confidence; the self baseline adds
reported confidence without root features, and the fusion variant combines both. All three use
identical grouped folds, preprocessing, and regularization grid in development.

\begin{figure*}[t]
\centering
\includegraphics[width=\textwidth]{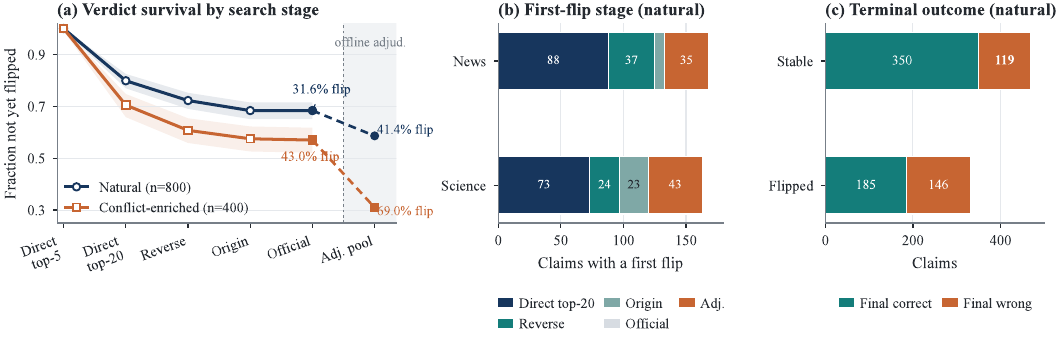}
\caption{Evidence fragility across two observable horizons.
(a) Verdict survival for natural and conflict-enriched base claims through the deployable trajectory
and offline adjudication. (b) Natural-cohort first-flip stages by domain. (c) Terminal correctness
among stable and flipped natural claims. The adjudication pool supplies reference outcomes, not a
sixth search action.}
\label{fig:benchmark-fragility}
\end{figure*}

\subsection{Budgeted Fragility Control}

The forecast becomes a search priority through the probability that the current verdict will not
survive the remaining fixed trajectory,
\begin{equation}
 r_{it}=1-S_{it}(B)=p^{\mathrm c}_{it}+p^{\mathrm h}_{it}+p^{\mathrm l}_{it}.
\end{equation}
Given a suffix-admission budget $\rho$---the fraction of trajectories at direct top-5 allowed to enter
further search---\method{} ranks current answers by $r_{it}$ and advances the top $\rho$ fraction
through the next fixed evidence stage. Selected trajectories then follow the remaining declared stages. The system regenerates
after each visited stage and stops at the first observed verdict change. The discovered flip is then routed to answer updating or
abstention; our measured conservative instantiation abstains, so a changed verdict is never silently
presented as stable. Answers outside the selected set stop immediately, while selected answers that
survive the suffix retain their verdict. This is budgeted control over the declared trajectory, not
open-ended query planning.

The operational controller uses the root-plus-confidence forecast because internal confidence and
external evidence state are complementary for resource allocation. \sieveroot{} remains the primary
evidence-only scientific model, and the self-confidence controller uses the identical ranking and
stopping rule as the strong comparator. At matched answer coverage, the comparison therefore asks
how much search each forecast needs to discover the same amount of future instability.

\paragraph{Forecast certificate.}
The certificate reports stagewise survival and expected/likely flip stage; corrective, harmful, and
lateral probabilities; the four current-to-horizon correctness states; and current and horizon
correctness probabilities. Its action is \textsc{Stop}, \textsc{Search-next}, or \textsc{Abstain}.
The provider snapshot and fixed search policy remain part of the certificate.

\section{Experimental Setup}

\paragraph{Data partitions and frozen protocol.}
The 1,200-claim base benchmark divides into 720 train, 240 development, and 240 test claims. A separate
multi-generator development pool supplies 236 claims and 1,174 valid five-prefix claim--generator
trajectories (4,696 landmarks); six model-specific trajectories are missing from the $236\times5$
cross-product after prespecified completeness filtering. The independently selected confirmation
contains 90 news and 90 science claims, five generators, five prefixes, 900 trajectories, and 3,600
actionable landmarks. Forecast models, features, prompts, and statistics were frozen before
confirmation, with no refit or threshold adjustment. The 60\% suffix-admission budget is selected on
claim-grouped development replay and then applied without forecast refitting to the frozen
confirmation trajectories. The 120-claim live-Web artifact is a separate provider-shift collection.

\paragraph{Models.}
Five API answerers share one OpenAI-compatible, temperature-zero gateway: GPT-5.5, GPT-5.4-mini,
Gemini-3.1-Flash-Lite, DeepSeek-V4-Flash, and Qwen3.7-Plus. Tools and DeepSeek/Qwen reasoning modes
are disabled. For passage annotation, GPT-5.4-mini supplies frozen claim--passage stance labels,
while provenance roots use the deterministic pair-local rules. Live retrieval uses four Tavily searches per claim, disables
provider-generated answers, and logs order, score, URL, content, request ID, latency, and credits.

\paragraph{Baselines and metrics.}
The strong external forecast baseline uses answer self-confidence, current verdict, generator, and
domain. \sieveroot{} is the method; root-plus-confidence is a fusion variant. Forecast metrics are
corrective, harmful, and lateral one-vs-rest AUROC; the prespecified corrective/harmful directional
macro-AUROC; three-cause macro-AUROC; exact-time cause NLL; integrated Brier score; and actionable
transition NLL. Macro-AUROC uses a claim-clustered interval. The per-generator breakdown measures
pooled-model consistency rather than cross-model transfer because generator identity is a feature.
For control, \method{} and self-confidence receive the same suffix-admission budget and fixed stopping
rule. We report future-flip recall, answer coverage after routing observed flips to abstention,
selective accuracy, searches, and all prompt plus completion tokens generated at actually visited
answer prefixes. Post-hoc matched comparisons evaluate policies at approximately matched flip recall
and answer coverage.

\section{Results}

Results first establish when and how fragility appears (\textbf{RQ1}), then test whether the current
evidence state can forecast it (\textbf{RQ2}), and finally ask whether that forecast allocates search
efficiently (\textbf{RQ3}).

\begin{figure*}[t!]
\centering
\includegraphics[width=\textwidth]{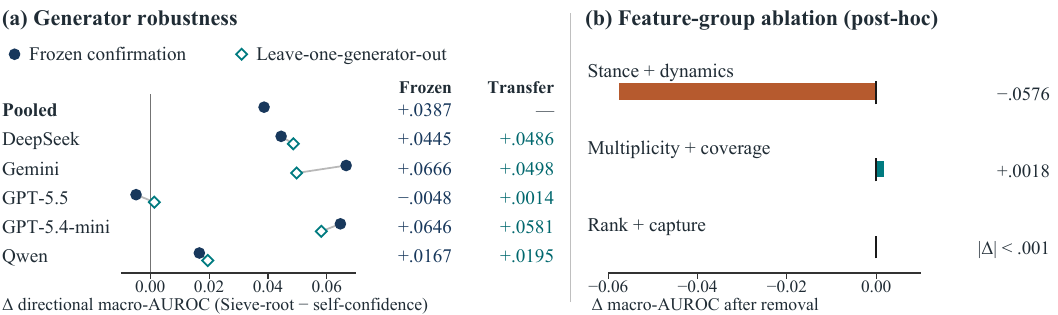}
\caption{Generator robustness and predictive mechanism.
(a) \sieveroot{} improves over self-confidence for four of five generators on frozen confirmation
and all five in leave-one-generator-out transfer (open diamonds). (b) Only removing stance
composition and prefix dynamics causes a material AUROC loss; auxiliary feature groups contribute
little.}
\label{fig:robustness-mechanism}
\end{figure*}

\subsection{RQ1: When and How Does Fragility Surface?}

Figure~\ref{fig:benchmark-fragility} shows that by official/registry search, 253 of 800 natural
claims (31.6\%) and 172 of 400 conflict-enriched claims (43.0\%) have flipped. Comparing against the
broader eligible-root pool raises these measurements to 331 (41.4\%) and 276 (69.0\%),
respectively. Across this extended adjudication horizon, natural answer accuracy rises from 54.4\%
at direct top-5 to 66.9\% at adjudication, yet 119 trajectories remain stable but wrong. Fragility
is therefore both common and directional: survival alone cannot distinguish robust correct answers
from wrong answers that resist correction.

\paragraph{When does fragility surface?}
The 253 natural-sample flips inside the deployable trajectory are concentrated early but not
confined to deeper ranking: 161 (63.6\%) first occur when direct top-5 expands to direct top-20,
61 (24.1\%) at reverse search, and 31 (12.3\%) at origin tracing. The extended eligible-root
analysis reveals 78 additional first flips. Science claims are especially provenance-sensitive:
23 first flip at origin tracing, compared with 8 news claims, and 43 more flip under adjudication,
compared with 35 news claims. Consequently, ``more search'' is not a homogeneous intervention; the
likely stage is part of the forecast target.

\paragraph{Why direction and correctness must be separated.}
At the extended horizon, 331 natural trajectories have flipped: 185 end correct, whereas 146 remain
wrong. Among the 469 trajectories whose verdict never changes, 119 (25.4\%) are nevertheless wrong.
A binary stability predictor would treat these stable-but-wrong cases as safe. The competing-risk
head distinguishes corrective from harmful or lateral flips, while the four-state head separately
estimates current and horizon correctness; together they distinguish answer survival from answer
quality.

\subsection{RQ2: Can Evidence State Forecast Future Flips?}

Table~\ref{tab:main-results} gives the primary result on 180 untouched claims (900 trajectories,
3,600 actionable landmarks). \sieveroot{} reaches .889 directional macro-AUROC versus .851 for
self-confidence, a +.0387 gain with claim-clustered 95\% CI [.0171, .0645]. Corrective and harmful
AUROCs both exceed .87. Lateral flips also improve substantially (.678 versus .542), lifting the
complete three-cause macro-AUROC from .748 to .819. Across the landmarks, the first-flip causes are
134 corrective, 211 harmful, and 216 lateral, with 3,039 censored. Exact-time NLL, integrated Brier,
and transition NLL all improve as well.

\begin{table}[t]
\centering
\small
\setlength{\tabcolsep}{3.2pt}
\begin{tabular}{@{}lrrr@{}}
\toprule
Metric & Root & Self & $\Delta$\\
\midrule
\textbf{C/H macro-AUROC} & \textbf{.889} & .851 & \textbf{+.039}\\
Corrective AUROC & .878 & .820 & +.058\\
Harmful AUROC & .901 & .881 & +.019\\
Lateral AUROC & .678 & .542 & +.135\\
C/H/L macro-AUROC & .819 & .748 & +.071\\
Exact-time NLL & .615 & .651 & $-.035$\\
Integrated Brier & .213 & .220 & $-.007$\\
Transition NLL & .904 & .913 & $-.009$\\
\bottomrule
\end{tabular}
\caption{Frozen untouched test (180 claims, 900 trajectories). The pooled directional $\Delta$ is
$+.039$ with claim-clustered 95\% CI $[+.017,+.064]$ (5,000 bootstrap replicates).}
\label{tab:main-results}
\end{table}

Figure~\ref{fig:robustness-mechanism}a shows positive frozen-confirmation gains for four of five
answerers; after leaving each generator out in turn, all five gains remain positive (mean +.0355).
Panel (b) shows that removing stance composition and prefix dynamics lowers macro-AUROC by .0576,
whereas auxiliary exposure summaries contribute little. With the other root features held fixed, page-weighted and root-weighted stance ratios yield
C/H macro-AUROCs of .8892 and .8894, respectively. Adding prior verdict history strengthens the
confidence baseline to .808 pooled three-cause (C/H/L) macro-AUROC, compared with .819 for
\sieveroot{} and .831 for \method{}. On the initial prefix where no verdict history exists yet,
\sieveroot{} and \method{} still reach .820 and .842 any-flip AUROC versus .793 for
self-confidence.

\begin{figure*}[t]
\centering
\includegraphics[width=.95\textwidth]{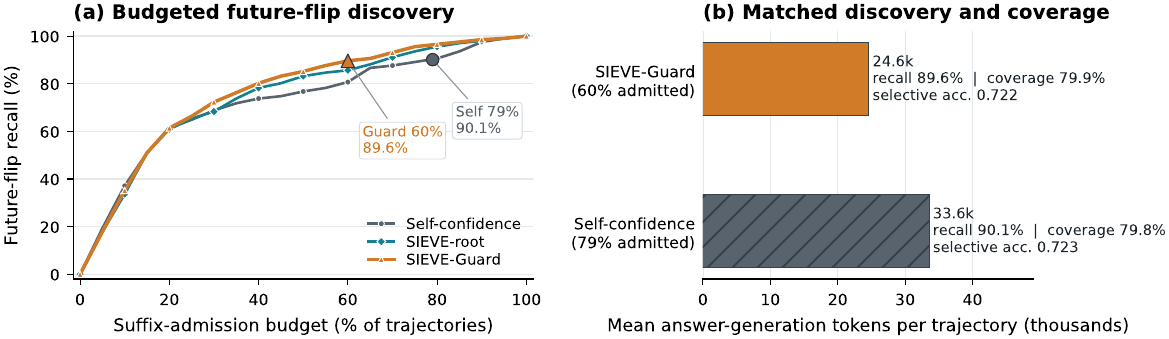}
\caption{Budgeted fragility control.
(a) At 60\% suffix admission, \method{} discovers 89.6\% of future flips.
(b) In an exploratory matched-discovery comparison at roughly 80\% answer coverage, it uses 26.7\%
fewer answer-generation tokens than self-confidence with essentially identical selective accuracy.}
\label{fig:budget-control}
\end{figure*}

\subsection{RQ3: Can Forecasts Allocate Search Efficiently?}

The operational decision begins at direct top-5. At that initial prefix, the \method{} fusion
forecast separates trajectories with any future flip at .842 AUROC, compared with .793 for
self-confidence, a +.0487 gain with claim-clustered 95\% CI [.0219, .0796]. This stronger
admission score matters when search is scarce: at the same fixed
60\% suffix-admission budget, \method{} discovers 181 of 202 future flips (89.6\%), whereas the
identical policy driven by self-confidence discovers 163 (80.7\%). The +8.9-point difference has
claim-clustered 95\% CI [3.8, 15.0]. The evidence-only \sieveroot{} reaches 85.6\%, and combining
it with confidence produces the strongest resource allocator.

Figure~\ref{fig:budget-control} shows the full tradeoff. In a post-hoc comparison at approximately matched future-flip
recall and answer coverage, self-confidence searches 79\% of trajectories; \method{} needs
60\%. Their coverage is 79.8\% versus 79.9\% and selective accuracy is .723 versus .722, but
mean answer-generation cost is 24.6k rather than 33.6k tokens per trajectory, a 26.7\%
reduction (claim-clustered 95\% CI [19.8\%, 33.9\%]). Mean searches fall from 2.95 to 2.39
(19.1\%). Development replay shows the same ordering.
Because both controllers share the suffix and first-flip stopping rule, their 100\%-admission
endpoints coincide; mid-budget gaps therefore isolate ranking efficiency.

\section{Discussion}

\subsection{Why Evidence State Predicts Fragility}

Page agreement is a poor proxy for independent agreement when many pages repeat the same report.
Provenance roots therefore define the source-level evidence units: pages within a root contribute one
aggregated stance, so derivative pages do not receive separate source-level votes. Over these units,
support/refute composition and stance conflict reveal whether the visible evidence is converging,
while prior-prefix verdict instability records whether earlier search has already disturbed the
answer. Removing stance composition and prefix dynamics lowers macro-AUROC by .0576, identifying
them as the main predictive state.

The other root-count, coverage, rank, and cross-query summaries describe how evidence became visible
and complement this state. A matched page-level diagnostic reaches nearly identical discrimination,
which locates the forecast signal in stance and dynamics while clarifying the role of roots:
source-level aggregation and an interpretable evidence state. The 91.4\% human merge confirmation
on legacy direct-copy pairs motivates its high-confidence copy branch. Finally, positive
leave-one-generator-out gains for all five answerers suggest that \sieveroot{} tracks evidence
conditions rather than a generator-specific confidence scale.

\subsection{From Forecasts to Search Decisions}

Self-confidence describes how certain a model is \emph{now}; an evidence-fragility forecast asks
whether that answer is likely to survive what search has not yet revealed. This distinction is
operational at the first decision point: \method{} improves any-future-flip AUROC from .793 to .842.
At the same 60\% search budget it finds 18 additional unstable trajectories, and in an exploratory
matched-discovery comparison it uses 26.7\% fewer answer-generation tokens and 19.1\% fewer
searches. The gain is
therefore not merely a better score: it concentrates retrieval on answers for which additional
evidence is most consequential.

The forecast also separates questions that a scalar confidence score entangles. Survival estimates
whether the current verdict will change; competing risks distinguish corrective, harmful, and
lateral changes; the transition head separates current from horizon correctness. This distinction
matters for the 119 stable-but-wrong natural trajectories: low flip risk does not imply a correct
answer. Together, these outputs support a simple interface---stop answers expected to survive,
search those at risk, and abstain upon observed flips (or, in future extensions, when neither
current nor future correctness is sufficiently safe).

\paragraph{Scope.}
The forecast is defined relative to a fixed evidence trajectory and provider snapshot. This
restriction makes ``more search'' observable and reproducible, but a new channel order or provider
defines a new forecast horizon. Roots may miss weak shared origins and stance labels can remain
ambiguous; both are natural targets for future benchmark extensions.

\section{Conclusion}

We introduced evidence-fragility forecasting: predicting whether, when, and how a categorical claim-verification
verdict will change under the evaluated retrieval policy. \bench{} represents claims as cumulative evidence
trajectories, making answer survival a falsifiable target rather than an intuition.
\sieveroot{} forecasts that target from root-balanced stance composition and prior-prefix
instability, improving directional macro-AUROC from .851 to .889. At the fixed 60\%
suffix-admission budget, \method{} discovers 89.6\% of future flips versus 80.7\% for
confidence-only control; in an exploratory matched-discovery comparison, it uses 26.7\% fewer
answer-generation tokens. This turns ``will this answer survive more search?'' into an actionable
decision.

\section*{Acknowledgments}
This work is carried out with the support of the Hunan Provincial Key Laboratory of Intelligent
and Parallel Analysis for Software Security (Ipass Lab) and is partially supported by the
National Natural Science Foundation of China (62272472) and the Science and Technology
Innovation Program of Hunan Province (2024RC3136).

\bibliography{references}

\begin{thebibliography}{38}
\providecommand{\natexlab}[1]{#1}

\bibitem[{Asai et~al.(2024)Asai, Wu, Wang, Sil, and
  Hajishirzi}]{asai2024selfrag}
Asai, A.; Wu, Z.; Wang, Y.; Sil, A.; and Hajishirzi, H. 2024.
\newblock {Self-RAG}: Learning to Retrieve, Generate, and Critique through
  Self-Reflection.
\newblock In \emph{International Conference on Learning Representations}.

\bibitem[{Borgeaud et~al.(2022)Borgeaud, Mensch, Hoffmann, Cai, Rutherford,
  Millican, Van Den~Driessche, Lespiau, Damoc, Clark, De~Las~Casas, Guy,
  Menick, Ring, Hennigan, Huang, Maggiore, Jones, Cassirer, Brock, Paganini,
  Irving, Vinyals, Osindero, Simonyan, Rae, Elsen, and
  Sifre}]{borgeaud2022retro}
Borgeaud, S.; Mensch, A.; Hoffmann, J.; Cai, T.; Rutherford, E.; Millican, K.;
  Van Den~Driessche, G.~B.; Lespiau, J.-B.; Damoc, B.; Clark, A.; De~Las~Casas,
  D.; Guy, A.; Menick, J.; Ring, R.; Hennigan, T.; Huang, S.; Maggiore, L.;
  Jones, C.; Cassirer, A.; Brock, A.; Paganini, M.; Irving, G.; Vinyals, O.;
  Osindero, S.; Simonyan, K.; Rae, J.; Elsen, E.; and Sifre, L. 2022.
\newblock Improving Language Models by Retrieving from Trillions of Tokens.
\newblock In \emph{Proceedings of ICML}, volume 162, 2206--2240.

\bibitem[{Broder(1997)}]{broder1997resemblance}
Broder, A.~Z. 1997.
\newblock On the Resemblance and Containment of Documents.
\newblock In \emph{Proceedings of Compression and Complexity of Sequences},
  21--29.

\bibitem[{Chen et~al.(2024)Chen, Zhang, Guo, Fan, and Cheng}]{chen2024risk}
Chen, L.; Zhang, R.; Guo, J.; Fan, Y.; and Cheng, X. 2024.
\newblock Controlling Risk of Retrieval-augmented Generation: A Counterfactual
  Prompting Framework.
\newblock In \emph{Findings of the Association for Computational Linguistics:
  EMNLP 2024}, 2380--2393.

\bibitem[{DeYoung et~al.(2020)DeYoung, Lehman, Nye, Marshall, and
  Wallace}]{deyoung2020evidence}
DeYoung, J.; Lehman, E.; Nye, B.; Marshall, I.~J.; and Wallace, B.~C. 2020.
\newblock Evidence Inference 2.0: More Data, Better Models.
\newblock In \emph{Proceedings of the BioNLP Workshop}, 123--132.

\bibitem[{Dong, Berti-\'{E}quille, and Srivastava(2009)}]{dong2009source}
Dong, X.~L.; Berti-\'{E}quille, L.; and Srivastava, D. 2009.
\newblock Integrating Conflicting Data: The Role of Source Dependence.
\newblock \emph{Proceedings of the VLDB Endowment}, 2(1): 550--561.

\bibitem[{Gao et~al.(2023{\natexlab{a}})Gao, Dai, Pasupat, Chen, Chaganty, Fan,
  Zhao, Lao, Lee, Juan, and Guu}]{gao2023rarr}
Gao, L.; Dai, Z.; Pasupat, P.; Chen, A.; Chaganty, A.~T.; Fan, Y.; Zhao, V.;
  Lao, N.; Lee, H.; Juan, D.-C.; and Guu, K. 2023{\natexlab{a}}.
\newblock {RARR}: Researching and Revising What Language Models Say, Using
  Language Models.
\newblock In \emph{Proceedings of ACL}, 16477--16508.

\bibitem[{Gao et~al.(2023{\natexlab{b}})Gao, Yen, Yu, and Chen}]{gao2023alce}
Gao, T.; Yen, H.; Yu, J.; and Chen, D. 2023{\natexlab{b}}.
\newblock Enabling Large Language Models to Generate Text with Citations.
\newblock In \emph{Proceedings of EMNLP}, 6465--6488.

\bibitem[{Geifman and El-Yaniv(2017)}]{geifman2017selective}
Geifman, Y.; and El-Yaniv, R. 2017.
\newblock Selective Classification for Deep Neural Networks.
\newblock In \emph{Advances in Neural Information Processing Systems},
  volume~30. Curran Associates, Inc.

\bibitem[{Guo et~al.(2017)Guo, Pleiss, Sun, and
  Weinberger}]{guo2017calibration}
Guo, C.; Pleiss, G.; Sun, Y.; and Weinberger, K.~Q. 2017.
\newblock On Calibration of Modern Neural Networks.
\newblock In \emph{Proceedings of ICML}, 1321--1330.

\bibitem[{Hong et~al.(2024)Hong, Kim, Kang, Myaeng, and
  Whang}]{hong2024gullible}
Hong, G.; Kim, J.; Kang, J.; Myaeng, S.-H.; and Whang, J.~J. 2024.
\newblock Why So Gullible? Enhancing the Robustness of Retrieval-Augmented
  Models against Counterfactual Noise.
\newblock In \emph{Findings of the Association for Computational Linguistics:
  NAACL 2024}, 2474--2495.

\bibitem[{Hwang et~al.(2025)Hwang, Park, Park, Kim, Park, and
  Ok}]{hwang2025reliability}
Hwang, J.; Park, J.; Park, H.; Kim, D.; Park, S.; and Ok, J. 2025.
\newblock Retrieval-Augmented Generation with Estimation of Source Reliability.
\newblock In \emph{Proceedings of EMNLP}, 34279--34303.

\bibitem[{Izacard et~al.(2023)Izacard, Lewis, Lomeli, Hosseini, Petroni,
  Schick, Dwivedi-Yu, Joulin, Riedel, and Grave}]{izacard2023atlas}
Izacard, G.; Lewis, P.; Lomeli, M.; Hosseini, L.; Petroni, F.; Schick, T.;
  Dwivedi-Yu, J.; Joulin, A.; Riedel, S.; and Grave, E. 2023.
\newblock {Atlas}: Few-shot Learning with Retrieval Augmented Language Models.
\newblock \emph{Journal of Machine Learning Research}, 24(251): 1--43.

\bibitem[{Jeong et~al.(2024)Jeong, Baek, Cho, Hwang, and
  Park}]{jeong2024adaptive}
Jeong, S.; Baek, J.; Cho, S.; Hwang, S.~J.; and Park, J. 2024.
\newblock {Adaptive-RAG}: Learning to Adapt Retrieval-Augmented Large Language
  Models through Question Complexity.
\newblock In \emph{Proceedings of NAACL}, 7036--7050.

\bibitem[{Jiang et~al.(2023)Jiang, Xu, Gao, Sun, Liu, Dwivedi-Yu, Yang, Callan,
  and Neubig}]{jiang2023flare}
Jiang, Z.; Xu, F.; Gao, L.; Sun, Z.; Liu, Q.; Dwivedi-Yu, J.; Yang, Y.; Callan,
  J.; and Neubig, G. 2023.
\newblock Active Retrieval Augmented Generation.
\newblock In \emph{Proceedings of EMNLP}, 7969--7992.

\bibitem[{Julka(2026)}]{julka2026lockin}
Julka, S. 2026.
\newblock When Confidence Takes the Wrong Path: Diagnosing Retrieval-State
  Lock-In in {RAG}.
\newblock \emph{arXiv preprint arXiv:2606.22728}.

\bibitem[{Karpukhin et~al.(2020)Karpukhin, Oguz, Min, Lewis, Wu, Edunov, Chen,
  and Yih}]{karpukhin2020dpr}
Karpukhin, V.; Oguz, B.; Min, S.; Lewis, P.; Wu, L.; Edunov, S.; Chen, D.; and
  Yih, W.-t. 2020.
\newblock Dense Passage Retrieval for Open-Domain Question Answering.
\newblock In \emph{Proceedings of EMNLP}, 6769--6781.

\bibitem[{Lee et~al.(2018)Lee, Zame, Yoon, and van~der Schaar}]{lee2018deephit}
Lee, C.; Zame, W.~R.; Yoon, J.; and van~der Schaar, M. 2018.
\newblock {DeepHit}: A Deep Learning Approach to Survival Analysis with
  Competing Risks.
\newblock In \emph{Proceedings of the AAAI Conference on Artificial
  Intelligence}, volume~32, 2314--2321.

\bibitem[{Lewis et~al.(2020)Lewis, Perez, Piktus, Petroni, Karpukhin, Goyal,
  K{\"u}ttler, Lewis, Yih, Rockt{\"a}schel, Riedel, and Kiela}]{lewis2020rag}
Lewis, P.; Perez, E.; Piktus, A.; Petroni, F.; Karpukhin, V.; Goyal, N.;
  K{\"u}ttler, H.; Lewis, M.; Yih, W.-t.; Rockt{\"a}schel, T.; Riedel, S.; and
  Kiela, D. 2020.
\newblock Retrieval-Augmented Generation for Knowledge-Intensive {NLP} Tasks.
\newblock In \emph{Advances in Neural Information Processing Systems},
  volume~33, 9459--9474.

\bibitem[{Li, Padman, and Krishnan(2026)}]{li2026sourcedependence}
Li, Y.; Padman, R.; and Krishnan, R. 2026.
\newblock Same Question, Different Source, Different Answer: Auditing
  Source-Dependence in Medical Multi-Source {RAG}.
\newblock \emph{arXiv preprint arXiv:2605.29084}.

\bibitem[{Manakul, Liusie, and Gales(2023)}]{manakul2023selfcheck}
Manakul, P.; Liusie, A.; and Gales, M. J.~F. 2023.
\newblock {SelfCheckGPT}: Zero-Resource Black-Box Hallucination Detection for
  Generative Large Language Models.
\newblock In \emph{Proceedings of EMNLP}, 9004--9017.

\bibitem[{Menick et~al.(2022)Menick, Trebacz, Mikulik, Aslanides, Song,
  Chadwick, Glaese, Young, Campbell-Gillingham, Irving, and
  McAleese}]{menick2022gophercite}
Menick, J.; Trebacz, M.; Mikulik, V.; Aslanides, J.; Song, F.; Chadwick, M.;
  Glaese, M.; Young, S.; Campbell-Gillingham, L.; Irving, G.; and McAleese, N.
  2022.
\newblock Teaching Language Models to Support Answers with Verified Quotes.
\newblock \emph{arXiv preprint arXiv:2203.11147}.

\bibitem[{Min et~al.(2023)Min, Krishna, Lyu, Lewis, Yih, Koh, Iyyer,
  Zettlemoyer, and Hajishirzi}]{min2023factscore}
Min, S.; Krishna, K.; Lyu, X.; Lewis, M.; Yih, W.-t.; Koh, P.; Iyyer, M.;
  Zettlemoyer, L.; and Hajishirzi, H. 2023.
\newblock {FActScore}: Fine-grained Atomic Evaluation of Factual Precision in
  Long Form Text Generation.
\newblock In \emph{Proceedings of EMNLP}, 12076--12100.

\bibitem[{Moskvoretskii et~al.(2025)Moskvoretskii, Marina, Salnikov, Ivanov,
  Pletenev, Galimzianova, Krayko, Konovalov, Nikishina, and
  Panchenko}]{moskvoretskii2025adaptive}
Moskvoretskii, V.; Marina, M.; Salnikov, M.; Ivanov, N.; Pletenev, S.;
  Galimzianova, D.; Krayko, N.; Konovalov, V.; Nikishina, I.; and Panchenko, A.
  2025.
\newblock Adaptive Retrieval Without Self-Knowledge? Bringing Uncertainty Back
  Home.
\newblock In \emph{Proceedings of the 63rd Annual Meeting of the Association
  for Computational Linguistics (Volume 1: Long Papers)}, 6355--6384.

\bibitem[{Nakano et~al.(2021)Nakano, Hilton, Balaji, Wu, Ouyang, Kim, Hesse,
  Jain, Kosaraju, Saunders, Jiang, Cobbe, Eloundou, Krueger, Button, Knight,
  Chess, and Schulman}]{nakano2021webgpt}
Nakano, R.; Hilton, J.; Balaji, S.; Wu, J.; Ouyang, L.; Kim, C.; Hesse, C.;
  Jain, S.; Kosaraju, V.; Saunders, W.; Jiang, X.; Cobbe, K.; Eloundou, T.;
  Krueger, G.; Button, K.; Knight, M.; Chess, B.; and Schulman, J. 2021.
\newblock {WebGPT}: Browser-Assisted Question-Answering with Human Feedback.
\newblock \emph{arXiv preprint arXiv:2112.09332}.

\bibitem[{Park, Cho, and Lee(2025)}]{park2025stoprag}
Park, J.; Cho, S.; and Lee, J.-Y. 2025.
\newblock {Stop-RAG}: Value-Based Retrieval Control for Iterative {RAG}.
\newblock \emph{arXiv preprint arXiv:2510.14337}.

\bibitem[{Per{\c{c}}in et~al.(2025)Per{\c{c}}in, Su, Syed, Howard, Kuvshinov,
  Schwinn, and Scholl}]{percin2025query}
Per{\c{c}}in, S.; Su, X.; Syed, Q.~S.; Howard, P.; Kuvshinov, A.; Schwinn, L.;
  and Scholl, K.-U. 2025.
\newblock Investigating the Robustness of Retrieval-Augmented Generation at the
  Query Level.
\newblock In \emph{Proceedings of the Fourth Workshop on Generation, Evaluation
  and Metrics}, 439--457.

\bibitem[{Qin et~al.(2026)Qin, Wei, Chen, and Wang}]{qin2026counterfactual}
Qin, H.; Wei, C.; Chen, Y.; and Wang, Y. 2026.
\newblock Counterfactual Reasoning for Retrieval-Augmented Generation.
\newblock In \emph{International Conference on Learning Representations}.

\bibitem[{Qiu, Han, and Huang(2026)}]{qiu2026sure}
Qiu, J.; Han, Z.; and Huang, C. 2026.
\newblock {SURE-RAG}: Sufficiency and Uncertainty-Aware Evidence Verification
  for Selective Retrieval-Augmented Generation.
\newblock \emph{arXiv preprint arXiv:2605.03534}.

\bibitem[{Schlichtkrull, Guo, and Vlachos(2023)}]{schlichtkrull2023averitec}
Schlichtkrull, M.~S.; Guo, Z.; and Vlachos, A. 2023.
\newblock {AVeriTeC}: A Dataset for Real-world Claim Verification with Evidence
  from the Web.
\newblock In \emph{Advances in Neural Information Processing Systems Datasets
  and Benchmarks Track}.

\bibitem[{Schmid and Berger(2021)}]{schmid2021competing}
Schmid, M.; and Berger, M. 2021.
\newblock Competing Risks Analysis for Discrete Time-to-Event Data.
\newblock \emph{{WIREs} Computational Statistics}, 13(5): e1529.

\bibitem[{Shi et~al.(2024)Shi, Min, Yasunaga, Seo, James, Lewis, Zettlemoyer,
  and Yih}]{shi2024replug}
Shi, W.; Min, S.; Yasunaga, M.; Seo, M.; James, R.; Lewis, M.; Zettlemoyer, L.;
  and Yih, W.-t. 2024.
\newblock {REPLUG}: Retrieval-Augmented Black-Box Language Models.
\newblock In \emph{Proceedings of NAACL}, 8371--8384.

\bibitem[{Song, Kim, and Iyyer(2024)}]{song2024veriscore}
Song, Y.; Kim, Y.; and Iyyer, M. 2024.
\newblock {VeriScore}: Evaluating the Factuality of Verifiable Claims in
  Long-form Text Generation.
\newblock In \emph{Findings of EMNLP}, 9447--9474.

\bibitem[{Su et~al.(2024)Su, Tang, Ai, Wu, and Liu}]{su2024dragin}
Su, W.; Tang, Y.; Ai, Q.; Wu, Z.; and Liu, Y. 2024.
\newblock {DRAGIN}: Dynamic Retrieval Augmented Generation Based on the
  Real-Time Information Needs of Large Language Models.
\newblock In \emph{Proceedings of the 62nd Annual Meeting of the Association
  for Computational Linguistics (Volume 1: Long Papers)}, 12991--13013.

\bibitem[{Wadden et~al.(2020)Wadden, Lin, Lo, Wang, van Zuylen, Cohan, and
  Hajishirzi}]{wadden2020scifact}
Wadden, D.; Lin, S.; Lo, K.; Wang, L.~L.; van Zuylen, M.; Cohan, A.; and
  Hajishirzi, H. 2020.
\newblock Fact or Fiction: Verifying Scientific Claims.
\newblock In \emph{Proceedings of EMNLP}, 7534--7550.

\bibitem[{Yoran et~al.(2024)Yoran, Wolfson, Ram, and Berant}]{yoran2024robust}
Yoran, O.; Wolfson, T.; Ram, O.; and Berant, J. 2024.
\newblock Making Retrieval-Augmented Language Models Robust to Irrelevant
  Context.
\newblock In \emph{International Conference on Learning Representations}.

\bibitem[{Zhang et~al.(2026)Zhang, Zhang, Pang, Zheng, and
  Zheng}]{zhang2026stable}
Zhang, Q.; Zhang, H.; Pang, L.; Zheng, H.-W.; and Zheng, Z. 2026.
\newblock {Stable-RAG}: Mitigating Retrieval-Permutation-Induced Hallucinations
  in Retrieval-Augmented Generation.
\newblock In \emph{Proceedings of the 64th Annual Meeting of the Association
  for Computational Linguistics}, 25907--25926.

\bibitem[{Zhang, Ives, and Roth(2021)}]{zhang2021provenance}
Zhang, Y.; Ives, Z.; and Roth, D. 2021.
\newblock What is Your Article Based On? Inferring Fine-grained Provenance.
\newblock In \emph{Proceedings of the 59th Annual Meeting of the Association
  for Computational Linguistics and the 11th International Joint Conference on
  Natural Language Processing}, 5894--5903.

\end{thebibliography}

\end{document}